\documentclass[aps,prl,amsmath,amssymb,amsfonts,superscriptaddress,reprint]{revtex4-2}

\usepackage{dcolumn}
\usepackage{siunitx}
\usepackage{easyReview}
\usepackage{upgreek}
\usepackage[T1]{fontenc}
\usepackage[normalem]{ulem}
\usepackage{bm} 
\usepackage{amssymb}
\usepackage{amsfonts} 
\usepackage{amsmath} 

\usepackage{graphicx} 

\usepackage{xcolor} 

\usepackage[pdftex,colorlinks=true,allcolors=blue,breaklinks=true]{hyperref}  

\usepackage[utf8]{inputenc} 
\usepackage{textgreek}

\definecolor{g-blue}{rgb}{0.83,0.95,1}
\definecolor{g-yellow}{rgb}{1,1,0.7}
\definecolor{g-green}{rgb}{0.9,1,0.9}
\definecolor{green}{rgb}{0,0.6,0}
\definecolor{cyan}{rgb}{0,0.7,0.7}
\definecolor{black}{rgb}{0,0,0}
\definecolor{grey}{rgb}{0.4,0.4,0.4}
\definecolor{nature-blue}{rgb}{0.0,0.200,0.500}

\def \ed {\end{document}}
\def\Fbox#1{\vskip1ex\hbox to 8.5cm{\hfil\fboxsep0.3cm\fbox{%
		\parbox{8.0cm}{#1}}\hfil}\vskip1ex\noindent}  

\def\be{\begin{equation}}
\def\ee{\end{equation}}
\def\bea{\begin{eqnarray}}
\def\eea{\end{eqnarray}}
\def\bse{\begin{subequations}}
\def\ese{\end{subequations}}

\let \= \equiv  
\let\*\cdot 
\let\^\widehat 
\let\-\overline

\def\1{\bm1}

\def\<{\left\langle}    \def\>{\right\rangle}
\def\({\left(}          \def\){\right)}
\def\[ {\left[}         \def\]{\right]}

\newcommand{\RPTU}{\affiliation{Fachbereich Physik and Landesforschungszentrum OPTIMAS, Rheinland-Pf\"alzische Technische Universit\"at Kaiserslautern-Landau, 67663 Kaiserslautern, Germany}}

\begin{document}

\title[Physical Review Letters]
{Extending the lifetime of a magnon Bose--Einstein condensate \\ through spectrally selective replenishment}

    \author{Franziska~K\"uhn-Neusius}
    \email{fkuehn@rptu.de}
    \RPTU

    \author{Matthias~R.~Schweizer}
    \RPTU

    \author{Vitaliy~I.~Vasyuchka}
    \RPTU

    \author{Axel~Pelster}
	\RPTU


    \author{Burkard~Hillebrands}
	\RPTU

    \author{Mathias~Weiler}
	\email{mweiler@rptu.de}
	\RPTU

	\author{Alexander~A.~Serga}
 	\email{serha@rptu.de}
	\RPTU

\date{\today}

\begin{abstract}  
The finite lifetime of a magnon Bose--Einstein condensate limits its supercurrent transport while constraining the formation, propagation, and interaction of collective excitations within the condensate. Sustaining the condensed state requires replenishing lost magnons, yet strong magnon injection can itself deplete this state. Here, we address this challenge using two-tone parametric pumping, in which a delayed second pulse with an independently tunable frequency acts on a condensate prepared by the first. We find that a second pulse, which produces no detectable signal at the spectral bottom when applied alone, induces pronounced growth of the low-energy magnon population after condensate preparation, revealing a strong dependence of replenishment on the initial state. By selecting the second-pulse frequency and power, we achieve replenishment without initial suppression and more than double the characteristic decay time. Frequency-selective magnon injection thus extends condensate persistence beyond free decay, opening a route to sustained collective dynamics and coherent condensate transport.
\end{abstract}

\maketitle 
Bose--Einstein condensation was originally introduced by Einstein as the macroscopic occupation of the lowest-energy state of an ideal Bose gas in thermodynamic equilibrium~\cite{Einstein1925in2005, Anderson1995, Davis1995}. More than four decades later, Fr\"ohlich proposed that a continuously driven dissipative multimode system could exhibit a Bose-like condensation, with the supplied energy accumulating macroscopically in its lowest-frequency mode~\cite{Froehlich1968}. This idea anticipated condensation sustained by energy supply, mode coupling, and dissipation in open bosonic systems~\cite{Bloch2022}. Examples of Bose--Einstein condensation in open systems of nonconserved bosonic excitations include photons in dye-filled~\cite{Klaers2010} and semiconductor~\cite{Schofield2024, Pieczarka2024} microcavities, exciton-polaritons~\cite{Kasprzak2006}, and magnons~\cite{Demokritov2006, Maekinen2024}.

Magnon Bose--Einstein condensates (BECs) in magnetic solids are formed even at room temperature in films of yttrium iron garnet ($\mathrm{Y}_3\mathrm{Fe}_5\mathrm{O}_{12}$, YIG)~\cite{Demokritov2006, Schneider2020, Divinskiy2021}, a low-damping ferrimagnetic material widely used for studies of magnon dynamics~\cite{Cherepanov1993, Arsad2023, Serga2010}. With magnetically tunable spectra and broad optical and microwave access, these condensates provide a particularly versatile platform for studying coherent collective phenomena~\cite{Dzyapko2008Microwave, Rezende2009, NowikBoltyk2012, Bozhko2016, Bozhko2019, Borisenko2020, Pirro2021, Koster2026} in which phase-gradient-driven supercurrents~\cite{Bozhko2016}, propagating Bogoliubov excitations~\cite{Bozhko2019}, and, most recently, the spontaneous emergence of a macroscopic condensate phase independent of the phase of the external drive~\cite{Koster2026} have been observed. Beyond fundamental studies of collective dynamics, magnon condensates have also been explored as active media for coherent microwave and magnon generation~\cite{Dzyapko2008Microwave, NowikBoltyk2019} and for room-temperature information-processing schemes based on coherent control of two-component condensates~\cite{Mohseni2022}.

\begin{figure}[t]
 \includegraphics[width=1\columnwidth]{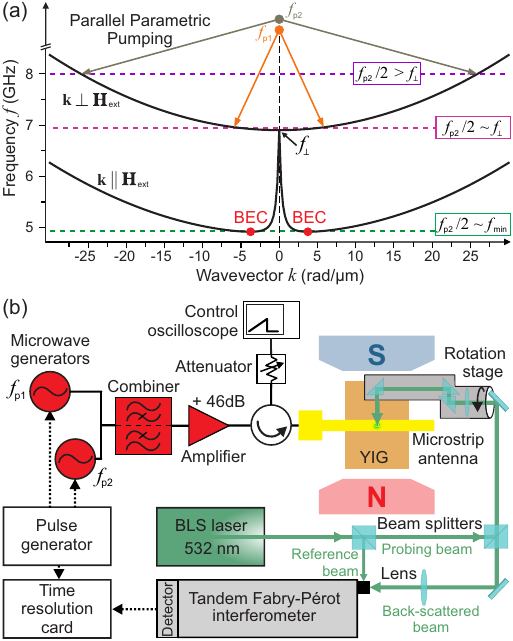}
   \caption{\label{f:setup} 
    (a) Dispersion relations of the fundamental magnon mode, with a quasiuniform profile of the dynamic magnetization across the film thickness, calculated for an external magnetic field of $171.86\,\mathrm{mT}$. The first pulse has frequency $f_{\mathrm{p1}}=13.9\,\mathrm{GHz}$ and parametrically excites magnons at $f_{\mathrm{p1}}/2=6.95\,\mathrm{GHz}$. For the second pulse, the horizontal lines indicate the three chosen characteristic-frequency regimes. (b) Schematic view of the experimental setup. The green beam path shows the BLS module, which serves as the primary means of detection, while the upper-left part (red) shows the generation of the two-tone pumping sequences via external microwave pumping. The sample, a 7.8-\textmu m-thick YIG film positioned on a broadband antenna, is placed in an external magnetic field of 171.86\,mT.  
           }
\end{figure}

However, the finite lifetime of quasiparticles poses a common challenge in maintaining their condensates: external pumping must compensate for particle losses while preserving the collective state~\cite{Bloch2022, Kasprzak2006, Safranski2017}. Sustaining a magnon BEC would enable coherent transport and collective dynamics to be explored beyond the transient regime. Parametric pumping is particularly well suited for this purpose because it enables efficient, spectrally selective injection of dense magnon populations: microwave photons generate magnon pairs at half the pumping frequency, while subsequent magnon--magnon scattering transfers the injected population toward the spectral minima [Fig.~\ref{f:setup}(a)]~\cite{Demokritov2006, Demidov2007, Demidov2008, Kuehn2026}. This transfer can proceed through a multistage cascade or, under appropriate spectral conditions, via kinetic instability~\cite{Lavrinenko1981, Melkov1994}, thereby providing a much more efficient direct channel to low-energy states~\cite{Kreil2018, Lvov2024}. Recent experiments have shown that magnon transfer toward the spectral minima and the resulting condensate population can be strongly modified by the
pumping conditions~\cite{Kuehn2026, Bailey2026}, suggesting a route to controlling condensate population dynamics.

Such replenishment, however, faces a fundamental difficulty: the parametrically excited magnons are not a passive particle reservoir. In earlier two-pulse experiments, employing a sequence of two identical microwave pulses, the application of the second pumping pulse to a freely evolving magnon BEC caused an immediate reduction of its population, attributed to the excess energy injected into the low-frequency magnon gas and the delayed establishment of evaporative supercooling~\cite{Serga2014}. 
Above the condensation threshold, increasing pump power broadens the BEC's linewidth~\cite{Dzyapko2017}; strong pumping has also been associated with frequency mixing and partial decoherence, followed by a narrower coherent state after switch-off~\cite{Kreil2019, Noack2021}.
Thus, the same pumping that increases the total magnon population can also deplete the condensate. 

The central question is therefore how to supply additional magnons to an existing condensate without inducing its depletion. Because the injected magnons can reach the spectral minimum through different scattering pathways, the balance between condensate depletion and replenishment may depend on the spectral region in which they are generated.

Here, we use two-tone parametric pumping~\cite{Kim2024, Soares2026} to control the replenishment and, thus, the lifetime of a magnon Bose--Einstein condensate. An initial pulse with frequency $f_\mathrm{p1}$ prepares the condensate, while a delayed second pulse with frequency $f_\mathrm{p2}$ provides an independently tunable drive whose frequency selects the spectral region of parametric magnon injection [Fig.~\ref{f:setup}(a)]. We show that a short second pulse can induce pronounced growth of the low-energy population after condensate preparation, although the same pulse alone produces no detectable population near the spectral minimum. By varying frequency and power of this pulse, we identify conditions for replenishment without initial suppression and for extending the condensate decay time. This approach separates condensate preparation from subsequent feeding, opening a route to active control of condensate evolution.

The experiments were performed at room temperature on a $7.8\,\mu\mathrm{m}$-thick YIG film magnetized in plane by a static field $\mu_0 H_{\mathrm{ext}}=171.86\,\mathrm{mT}$. A broadband microwave antenna with a width of $30\,\mu\mathrm{m}$ enabled parametric excitation over a wide frequency range at a fixed bias field [Fig.~\ref{f:setup}(b)]. Signals from two independently controlled microwave generators at frequencies $f_\mathrm{p1}$ and $f_\mathrm{p2}$ were combined, amplified, and applied to the antenna as two sequential pumping pulses. \looseness=-1

The magnon dynamics were monitored by frequency- and time-resolved Brillouin light scattering (BLS) spectroscopy in a wavevector-selective pseudo-backscattering geometry~\cite{Bozhko2020, Dunagin2025}. A probing laser with a wavelength of $532\,\mathrm{nm}$ was used. The probing angle, set by the rotation stage in Fig.~\ref{f:setup}(b), was fixed at $11.48^\circ$ to maximize sensitivity to magnons with wavevectors at the global spectral minimum. The scattered light was analyzed by a tandem Fabry--P\'erot interferometer, yielding the time-resolved BLS intensity proportional to the magnon population within the detection frequency window.

\begin{figure*}[t]
 \includegraphics[width=1\textwidth]{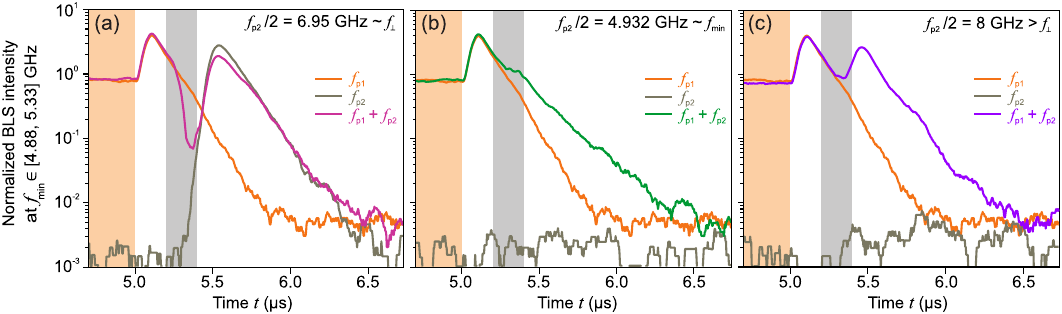}
   \caption{\label{f:frequencies}
    Time evolution of the normalized BLS intensity integrated over the frequency interval $f\in[4.88,5.33]\,\mathrm{GHz}$ around the spectral minimum for three characteristic frequencies of the second pumping tone:
    (a) $f_\mathrm{p2}/2=6.95\,\mathrm{GHz}\simeq f_{\perp}$,
    (b) $f_\mathrm{p2}/2=4.932\,\mathrm{GHz}\simeq f_{\min}$, and
    (c) $f_\mathrm{p2}/2=8\,\mathrm{GHz}>f_{\perp}$.
    In each panel, the orange curve shows the reference measurement with the first pumping pulse only, the gray curve the response to the second pulse only, and the colored curve the two-pulse sequence with both pumping tones applied. The orange shaded area indicates the final part of the first pumping pulse, with its right boundary marking the end of the pulse. The gray shaded area indicates the duration of the second pumping pulse. In panel (a), the two pumping pulses have the same frequency, $f_\mathrm{p2}=f_\mathrm{p1}$. The powers of both pumping pulses were fixed at $P_1=P_2=46\,\mathrm{dBm}$ for all measurements shown.
           }
\end{figure*}

To probe the response of an already formed magnon Bose--Einstein condensate, we employ the two-pulse pumping sequence illustrated in Fig.~\ref{f:frequencies}. The first pumping pulse with a duration of $5\,\mu\mathrm{s}$ is applied with a repetition period of $100\,\mu\mathrm{s}$ at a fixed frequency of $f_\mathrm{p1}=13.9\,\mathrm{GHz}$. Magnons are parametrically excited at half this frequency, $f_\mathrm{p1}/2=6.95\,\mathrm{GHz}\simeq f_{\perp}$, where $f_{\perp}$ denotes the minimum frequency of the transverse magnon branch with $\mathbf{k}\perp\mathbf{H}_{\mathrm{ext}}$ [see Fig.~\ref{f:setup}(a)]. 
This spectral region was deliberately chosen for preparation of the initial condensate. 
Near $f_{\perp}$, the lowest-threshold parametrically excited states belong to the transverse part of the magnon spectrum with $\mathbf{k}\perp\mathbf{H}_{\mathrm{ext}}$~\cite{Azevedo2026_arXiv}.
Our previous experiments indicate that, in the strong-pumping regime employed here, the fundamental transverse magnon mode shown in Fig.~\ref{f:setup}(a) becomes strongly populated~\cite{Serga2012}.
For these initially excited magnons, the kinetic-instability channel for direct transfer to the spectral bottom is forbidden by the energy- and momentum-conservation laws~\cite{Clausen2015}. 
The injected magnon population therefore reaches the lowest-energy states predominantly through a multistage thermalization process, forming a quasiequilibrium magnon gas from which Bose--Einstein condensation develops at the minima of the fundamental magnon branch with $\mathbf{k}\parallel\mathbf{H}_{\mathrm{ext}}$ [see Fig.~\ref{f:setup}(a)]. Magnon states with $\mathbf{k}\parallel\mathbf{H}_{\mathrm{ext}}$ and $\mathbf{k}\perp\mathbf{H}_{\mathrm{ext}}$ coexist in the same film at a fixed sample orientation.

After the first pumping pulse is switched off, the injected magnons continue to redistribute toward the spectral minimum, giving rise to the characteristic post-pump increase of the BLS intensity associated with the formation of the condensate~\cite{Serga2014}. A second, shorter pumping pulse is then applied to the already formed condensate with a 200\,ns delay. While the external magnetic field and, consequently, the magnon spectrum remain the same, the frequency $f_\mathrm{p2}$ of the second pulse is varied over a wide range, thereby changing the spectral region where parametric magnons are generated.

Figure~\ref{f:frequencies} compares the resulting dynamics for the three characteristic positions of the parametric excitation frequency $f_\mathrm{p2}/2$ relative to the magnon spectrum, as introduced in Fig.~\ref{f:setup}(a). For each frequency, three measurements are shown: excitation by the first pulse alone (orange line), excitation by the second pulse alone (grey line), and the complete two-pulse sequence. This comparison allows the condensate's response to the second pumping pulse to be separated from the population of low-energy magnons generated exclusively by this pulse.

When the second pulse is applied at $f_\mathrm{p2}/2=f_\mathrm{p1}/2=6.95\,\mathrm{GHz}\simeq f_{\perp}$, corresponding to the excitation conditions of the first pulse, Fig.~\ref{f:frequencies}(a) shows a pronounced depletion of the condensate immediately after the second pulse is switched on. This behavior reproduces the characteristic pump-induced suppression observed in earlier two-pulse experiments \cite{Serga2014}. After the second pulse is switched off, the low-energy population rises again and forms a second post-pump maximum. 

A qualitatively different response appears when the parametric excitation frequency reaches the bottom of the spectrum [Fig.~\ref{f:frequencies}(b)]. For $f_\mathrm{p2}/2=4.932\,\mathrm{GHz}\simeq f_{\min}$, the second pulse noticeably slows the decay of the low-energy magnon population compared with the first-pulse reference. At the same time, the second pulse applied alone produces no detectable signal, nor even a measurable increase in the noise level within the detected spectral range. The absence of any independently generated low-energy signal shows that the slower decay cannot be explained by a simple superposition with a low-energy population created by the second pulse alone. Instead, the second pumping tone modifies the relaxation dynamics and feeding of the pre-existing low-energy magnon population, thereby extending the condensate lifetime.

A particularly striking response is observed for $f_\mathrm{p2}/2=8\,\mathrm{GHz}>f_{\perp}$ [Fig.~\ref{f:frequencies}(c)], where the kinetic instability process is allowed \cite{Kreil2018}. For the $200$-ns second pulse used here, high-frequency pumping alone produces no detectable population near the spectral minimum, whereas in the presence of the pre-existing condensate it induces a pronounced delayed growth of the low-energy magnon population. The strong dependence on the initial state demonstrates that the transfer toward the spectral bottom is substantially enhanced by the pre-existing low-energy population rather than being determined solely by the availability of a kinetic-instability channel. Such behavior points to a stimulated, state-dependent transfer process, consistent with nonlinear kinetic-instability theory, in which the growth of the bottom population is enhanced by already occupied low-energy states~\cite{Lvov2024}, and with correlation-enhanced interactions between a magnon BEC and phase-correlated parametric magnon pairs~\cite{Lvov2023}. Since the present BLS measurements probe the low-energy population but not its phase, they do not distinguish between direct feeding of the condensate and replenishment through nearby gaseous states that subsequently scatter into it.

\begin{figure}[t]
 \includegraphics[width=1\columnwidth]{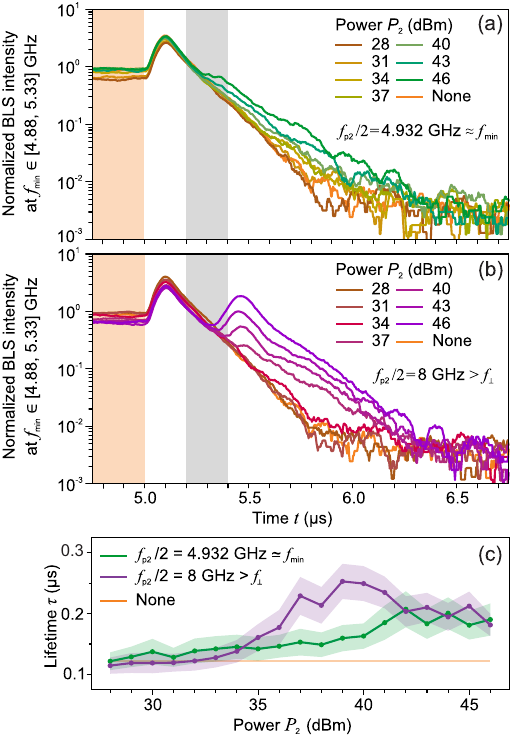}
   \caption{\label{f:powers}
    Power dependence of the magnon condensate lifetime under the action of the second pumping pulse. The normalized BLS intensity integrated over the frequency interval $f\in[4.88,5.33]\,\mathrm{GHz}$ is shown for (a) $f_\mathrm{p2}=9.864\,\mathrm{GHz}$ ($f_\mathrm{p2}/2=4.932\,\mathrm{GHz}\simeq f_{\min}$) and (b) $f_\mathrm{p2}=16\,\mathrm{GHz}$ ($f_\mathrm{p2}/2=8\,\mathrm{GHz}>f_\perp$). The power of the first pumping pulse is fixed at $P_1=46\,\mathrm{dBm}$, while the power $P_2$ of the second pulse is varied from $28$ to $46\,\mathrm{dBm}$. The orange shaded area indicates the final part of the first pumping pulse, with its right boundary marking the end of the pulse. The gray shaded area indicates the duration of the second pumping pulse. (c) Condensate lifetime $\tau$ as a function of $P_2$, extracted by fitting the BLS intensity decay using a more finely sampled set of pumping powers than shown in (a) and (b). The shaded bands in (c) represent one standard deviation of the condensate lifetimes extracted from individual measurement repetitions. The horizontal line indicates the lifetime measured without the second pumping pulse. \looseness=-1
           }
\end{figure}

Figure~3 demonstrates how the lifetime of the magnon condensate can be controlled by varying the power of the second pumping pulse at two selected frequencies. 
For $f_\mathrm{p2}/2\simeq f_{\min}$ [Fig.~\ref{f:powers}(a)], increasing $P_2$ progressively prolongs the low-energy population without producing a secondary maximum over the investigated power range. This behavior is consistent with additional feeding that increasingly compensates condensate losses but remains insufficient to produce net population growth.

For $f_\mathrm{p2}/2=8\,\mathrm{GHz}$ [Fig.~\ref{f:powers}(b)], increasing $P_2$ initially slows the decay of the condensate. At higher powers, the condensate population exhibits delayed growth and develops a pronounced secondary maximum. 
This behavior suggests that the second pulse creates a transient reservoir of injected magnons that continues to feed the condensate after the pulse ends. At lower powers, this influx partially compensates condensate losses and slows the decay. At higher powers, the influx exceeds the losses, causing the condensate population to grow. 

The condensate decay times $\tau$ are summarized in Fig.~\ref{f:powers}(c). They were extracted by fitting the BLS intensity to an exponential function after the population maximum, within individually selected decay intervals that appeared approximately linear on a semilogarithmic scale. Near $f_{\min}$, the decay time increases moderately with $P_2$, whereas at $f_\mathrm{p2}/2=8\,\mathrm{GHz}$ it more than doubles at intermediate powers. Further increasing $P_2$ reduces the fitted decay time from its maximum, revealing a nonmonotonic dependence on pumping power. One possible explanation is that stronger pumping accelerates the transfer of magnons from the injected reservoir to the low-energy states, producing a more pronounced secondary maximum but depleting the reservoir more rapidly and thereby shortening the duration of additional feeding. These results establish the second pumping frequency and power as independent control parameters for extending the condensate lifetime.


An important consequence of these observations is that both replenishment regimes avoid the initial depletion observed for excitation near $f_{\perp}$ over the entire investigated power range.
This indicates that pump-induced depletion depends on the spectral region of magnon injection rather than being a generic consequence of strong parametric pumping. 

A possible origin of such spectral selectivity lies in the different pathways by which the injected magnons reach the low-energy part of the spectrum. Near $f_{\perp}$, where the kinetic-instability channel toward the spectral bottom is forbidden, the injected magnons are transferred predominantly through multistage scattering and thermalization. In this cascade-dominated regime, the low-energy magnon population can approach a local quasiequilibrium characterized by an effective spectral temperature and chemical potential~\cite{Serga2014, Rckriegel2015}. Strong pumping has been shown to overheat this low-energy magnon gas, thereby reducing the condensate population during pumping, whereas switching the pumping off produces evaporative supercooling and a subsequent increase of the BEC density~\cite{Serga2014}. The depletion observed here near $f_{\perp}$ is consistent with this picture.

By contrast, replenishment can occur when the second tone provides an efficient population flux directly into, or into the immediate vicinity of, the spectral minimum. Such feeding does not necessarily arise from a single microscopic process. When allowed by the conservation laws, kinetic instability can bypass the multistage cascade and directly create a strongly nonequilibrium, highly populated cloud of magnons near the BEC states~\cite{Kreil2018, Lvov2024}. For $f_{\mathrm{p2}}/2\simeq f_{\min}$, direct parametric excitation of states close to the spectral minimum may provide an additional feeding channel, while a contribution from kinetic-instability processes cannot be excluded. In either case, the transfer does not necessarily proceed through the same cascade-dominated quasiequilibrium state as for excitation near $f_{\perp}$. Identifying the relative contributions of these processes and optimizing the pumping frequency, power, and temporal profile to extend the duration of replenishment and ultimately realize a continuously sustained magnon condensate remain subjects for future work.

Our results on spectrally selective replenishment connect to the broader question of how external driving shapes condensate dynamics in other open-dissipative quantum many-body systems. In exciton-polariton microcavities, nonresonant pump pulses create an exciton reservoir that feeds the condensate through stimulated scattering. The resulting photoluminescence spikes occur on picosecond time scales and resemble the response of a leaky integrate-and-fire (LIF) neuron~\cite{Tyszka2023}. External driving can also affect the interactions that govern collective dynamics. In dye-filled microcavities, pulsed pumping can induce an effective thermo-optic interaction between photons~\cite{Klaers2010, Klaers2011}, which affects the collective modes of the photon condensate~\cite{Stein2019}. To experimentally excite such collective modes, mechanical modulation of a semiconductor microcavity~\cite{Schofield2024, Pieczarka2024} at gigahertz frequencies has been suggested as a potentially more promising route than modulated pumping of a dye-filled microcavity~\cite{Vewinger2026}. In our magnon system, spectrally selective replenishment extends the time window available for collective condensate dynamics. Modulating the magnon influx in time could also provide a means of exciting collective modes.

In conclusion, two-tone pumping reveals a strong dependence of magnon condensate replenishment on the pre-existing low-energy population: a short pulse that produces no detectable spectral-bottom population alone induces pronounced population growth after condensate preparation. Selecting the injection frequency and power of two-tone pumping enables replenishment without initial suppression and more than doubles the characteristic decay time. These results provide a basis for investigating how a sustained magnon supply can support coherent condensate transport and collective dynamics.


    Acknowledgments---We thank M. Pieczarka for insightful discussions on open-dissipative quantum systems.
This study was funded by the Deutsche Forschungsgemeinschaft 
(DFG, German Research Foundation) via TRR 173 – 268565370 Spin+X (Projects B04 and B13) and TRR 185  –  277625399 OSCAR (Project B06).
Additional support was provided by the European Research Council (ERC) under the European Union’s Horizon Europe research and innovation programme (Consolidator Grant “MAWiCS,” Grant Agreement No. 101044526). OpenAI ChatGPT was used during manuscript preparation for language editing and notation checks. All calculations, physical interpretations, and scientific conclusions were developed and verified by the authors.


     Data availability---The data that support the findings of this article are openly available~\cite{data_availability}.



\bibliography{Two-tone_control} 
 
\end{document}